\documentclass[5p,times,twocolumn]{elsarticle}
\usepackage{amsmath,amssymb}
\usepackage{graphicx}
\usepackage{booktabs}
\usepackage{xcolor}
\usepackage{tikz}
\usetikzlibrary{arrows.meta}
\usepackage[colorlinks=true,linkcolor=blue,citecolor=blue,urlcolor=blue]{hyperref}

\journal{Journal of Subatomic Particles and Cosmology}

\newcommand{\Nt}{N_t}
\newcommand{\Ns}{N_x}
\newcommand{\Bfour}{B_4}
\newcommand{\Rfour}{R_4}
\newcommand{\ImO}{\mathrm{Im}\,\hat\Omega}
\newcommand{\Immu}{\mathrm{Im}\,\hat\mu}

\begin{document}
\AddToHookNext{shipout/foreground}{%
  \put(\dimexpr\paperwidth-25mm\relax,-22mm){%
    \makebox[0pt][r]{\normalfont\normalsize YITP-26-201}%
  }%
}
\begin{frontmatter}

\title{Locating the Roberge--Weiss tricritical point in heavy-quark QCD on the lattice}

\author[yitp]{Tatsuya Wada\corref{cor1}}
\ead{tatsuya.wada@yukawa.kyoto-u.ac.jp}
\cortext[cor1]{Corresponding author}
\author[yitp]{Masakiyo Kitazawa}   
\author[tsukuba]{Kazuyuki Kanaya}

\affiliation[yitp]{organization={Yukawa Institute for Theoretical Physics, Kyoto University},
            city={Kyoto}, postcode={606-8502}, country={Japan}}
\affiliation[tsukuba]{organization={Department of Physics, Institute of Pure and Applied Sciences, University of Tsukuba},city={Tsukuba}, postcode={305-8571}, country={Japan}}

\begin{abstract}
We propose a method to locate a tricritical point (TCP) using the derivative of
the Binder cumulant, and apply it to the TCP on the Roberge--Weiss
transition surface of heavy-quark QCD. We show that the leading logarithmic correction to finite-size scaling at the TCP in three spatial dimensions is suppressed in the ratio of the derivatives of the Binder cumulant with respect to the lattice gauge coupling, evaluated at two volumes. Using this ratio, a critical exponent can be extracted directly from numerical simulations without fitting the data.
We perform Monte Carlo simulations based on the hopping parameter expansion.
This enables high-statistics simulations on large volumes with aspect ratios up to $LT=\Ns/\Nt=15$, allowing us to study the
logarithmic correction at large volumes. For two-flavor QCD with Wilson fermions at $\Nt=4$, we estimate the location of the TCP to be $\kappa_{\rm TCP} \approx0.094$.
\end{abstract}


\end{frontmatter}

\section{Introduction}
\label{sec:intro}

The order of the finite-temperature QCD transition depends on the quark masses. At vanishing quark chemical potential ($\mu=0$), this dependence is summarized in the Columbia plot. At the physical point, the transition is a crossover~\cite{HotQCD:2018pds}, whereas in the infinitely heavy-quark limit, it becomes the first-order deconfinement transition of SU(3) Yang--Mills theory. The first-order region in the heavy-quark corner is bounded by a second-order critical line, which has been extensively studied on the lattice~\cite{Kiyohara:2021smr,Ashikawa:2024njc,Wada:2026abc}. Its extension to nonzero chemical potential, however, remains less well understood.

While the sign problem prevents direct Monte Carlo simulations at nonzero real $\hat\mu\equiv\mu/T$, the phase structure at imaginary chemical potential can be investigated numerically. There, a first-order Roberge--Weiss (RW) transition occurs at high temperatures~\cite{Roberge:1986mm}. Its endpoint is a triple point in the heavy-quark region, but becomes a second-order critical point as the quark masses are lowered (see Fig.~\ref{fig:phase}). These regions are separated by a tricritical point (TCP)~\cite{DElia:2009bzj,deForcrand:2010he}, which is a landmark of the phase structure at finite density, since it is connected to the critical line of heavy-quark QCD at zero and nonzero real $\mu$~\cite{Philipsen:2016hkv}. 

Previous studies investigated the heavy-quark TCP with staggered~\cite{DElia:2009bzj,deForcrand:2010he,Bonati:2010gi,Philipsen:2019ouy} and Wilson~\cite{Philipsen:2014rpa,Czaban:2016yte} fermions on lattices with aspect ratios up to $LT\simeq5$--$10$. Since the upper critical dimension of a TCP is three, finite-size scaling near the TCP in heavy-quark QCD receives logarithmic corrections, which enhance finite-size effects. Locating the TCP numerically therefore requires large-volume simulations. However, the Binder-cumulant analyses employed in the previous studies did not take the logarithmic corrections into account.

In the present study, we propose a method for extracting a critical exponent from derivatives of the Binder cumulant evaluated at two different volumes. The method is designed both to reduce the systematic bias associated with the fitting procedure and to take the logarithmic corrections into account, and is applicable to a broad class of systems. We apply it to the determination of the heavy-quark TCP using Monte Carlo simulations at $\hat\mu=i\pi$. The simulations based on the hopping-parameter expansion (HPE)~\cite{Kiyohara:2021smr,Ashikawa:2024njc} enable high-statistics simulations in large spatial volumes, allowing a precise investigation of tricritical behavior.

\section{Phase structure at imaginary chemical potential}
\label{sec:phase}

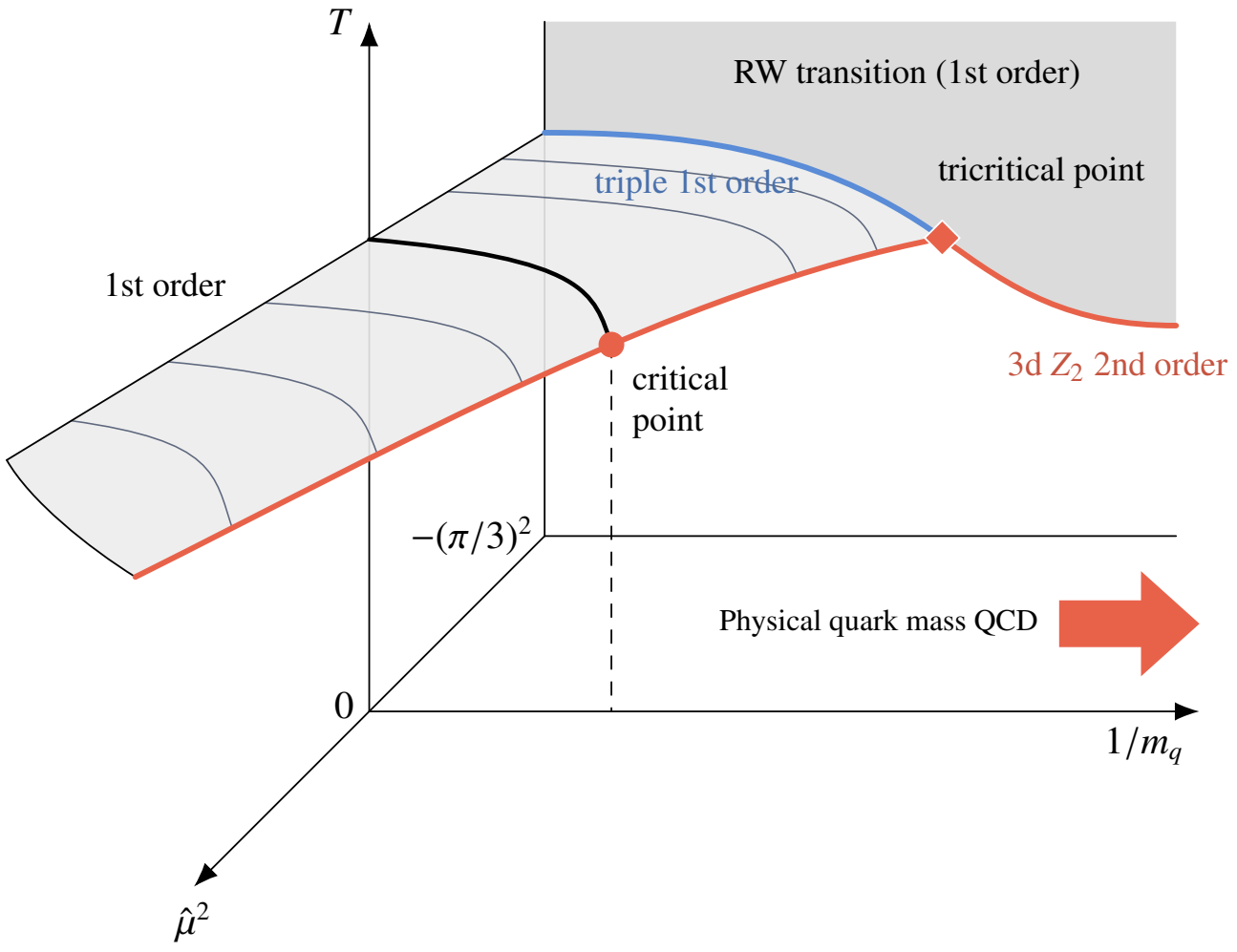
\begin{figure}[t]
  \centering
  \resizebox{\columnwidth}{!}{%
\begin{tikzpicture}[x=1cm,y=1cm,scale=0.95,line cap=round,line join=round,font=\small]
\definecolor{rwgray}{gray}{0.86}\definecolor{surf}{gray}{0.93}
\definecolor{critred}{RGB}{232,98,74}\definecolor{rwblue}{RGB}{90,140,215}\definecolor{navy}{RGB}{25,40,70}
\fill[rwgray] (1.5,4.95) .. controls (2.6,4.95) and (3.8,4.85) .. (4.9,4.05) .. controls (5.5,3.6) and (6.0,3.3) .. (6.9,3.3) -- (6.9,5.9) -- (1.5,5.9) -- cycle;
\draw[-{Latex[length=2mm]}] (0,0) -- (0,5.9) node[left] {$T$};
\draw[-{Latex[length=2mm]}] (0,0) -- (7.1,0) node[below left] {$1/m_q$};
\node[left,fill=white,inner sep=1pt] at (1.45,1.50) {$-(\pi/3)^2$};
\draw[-{Latex[length=2mm]}] (1.5,1.5) -- (-1.5,-1.5) node[below] {$\hat\mu^2$};
\node[below left] at (0,0.3) {$0$};
\draw (1.5,1.5) -- (6.9,1.5);
\draw (1.5,1.5) -- (1.5,5.9);
\fill[surf,fill opacity=0.9] (-3.100,2.150) -- (1.500,4.950) .. controls (2.6,4.95) and (3.8,4.85) .. (4.9,4.05) .. controls (2.600,3.600) and (0.300,2.300) .. (-2.000,1.150) .. controls (-2.4,1.4) and (-2.9,1.8) .. (-3.100,2.150) -- cycle;
\draw[navy!70,line width=0.35pt] (-2.548,2.486) .. controls (-1.310,2.315) and (-1.322,2.027) .. (-1.172,1.569);
\draw[navy!70,line width=0.35pt] (-1.720,2.990) .. controls (-0.109,2.843) and (-0.080,2.594) .. (0.070,2.198);
\draw[navy!70,line width=0.35pt] (-0.892,3.494) .. controls (1.092,3.365) and (1.162,3.147) .. (1.312,2.799);
\draw[navy!70,line width=0.35pt] (0.672,4.446) .. controls (3.359,4.313) and (3.508,4.088) .. (3.658,3.730);
\draw[navy!70,line width=0.35pt] (1.132,4.726) .. controls (4.026,4.577) and (4.198,4.326) .. (4.348,3.926);
\draw[line width=1pt] (0.000,4.037) .. controls (1.864,3.87) and (1.921,3.587) .. (2.071,3.137);
\draw (-3.100,2.150) -- (1.500,4.950);
\draw (-2.0,1.15) .. controls (-2.4,1.4) and (-2.9,1.8) .. (-3.100,2.150);
\draw[rwblue,line width=1.3pt] (1.5,4.95) .. controls (2.6,4.95) and (3.8,4.85) .. (4.9,4.05);
\draw[critred,line width=1.3pt] (-2.000,1.150) .. controls (0.300,2.300) and (2.600,3.600) .. (4.900,4.050);
\draw[critred,line width=1.3pt] (4.9,4.05) .. controls (5.5,3.6) and (6.0,3.3) .. (6.9,3.3);
\draw[dashed] (2.071,3.137) -- (2.071,0);
\fill[critred] (2.071,3.137) circle (0.11);
\fill[critred,draw=white,line width=0.4pt] (4.9,4.05) +(0,0.15) -- +(0.15,0) -- +(0,-0.15) -- +(-0.15,0) -- cycle;
\node[below right,align=left,font=\footnotesize] at (2.121,3.087) {critical\\point};
\node[above,font=\footnotesize] at (5.75,4.35) {tricritical point};
\node[font=\footnotesize,align=center] at (4.6,5.45) {RW transition (1st order)};
\node[rwblue!80!black,font=\footnotesize,align=center] at (2.8,4.50) {triple 1st order};
\node[critred!85!black,font=\footnotesize] at (6.4,2.95) {3d $Z_2$ 2nd order};
\node[font=\footnotesize,align=center] at (-1.75,3.65) {1st order};
\fill[critred] (5.9,0.55) -- (6.6,0.55) -- (6.6,0.3) -- (7.1,0.75) -- (6.6,1.2) -- (6.6,0.95) -- (5.9,0.95) -- cycle;
\node[font=\scriptsize,align=right,left] at (5.85,0.75) {Physical quark mass QCD};
\end{tikzpicture}
  }
  \caption{Schematic phase diagram of $N_f=2$ heavy-quark QCD. The first-order
  deconfinement surface (shaded) is bounded by the critical line (red). On the
  RW plane $\Immu=\pi/3$ (back), the RW endpoints form lines of triple points (blue) and
  $Z_2$ critical points (red), which meet at the TCP (diamond).}
  \label{fig:phase}
\end{figure}

Figure~\ref{fig:phase} shows the phase structure of heavy-quark QCD in the
$(1/m_q,\hat\mu^2,T)$ space. A purely imaginary chemical potential corresponds to $\hat\mu^2<0$.
The partition function has the RW periodicity,
$Z(T,\hat\mu)=Z(T,\hat\mu+2\pi i/3)$~\cite{Roberge:1986mm},
and is even in $\hat\mu$ by charge conjugation, so that it suffices to consider
$0\le\Immu\le\pi/3$. We refer to the plane $\Immu=\pi/3$, i.e.,
$\hat\mu^2=-(\pi/3)^2$, at the back of Fig.~\ref{fig:phase} as the RW plane.

On the RW plane, two neighboring $Z_3$ sectors are degenerate for
$T>T_{\mathrm{RW}}$, and the system jumps from one to the other as $\Immu$ crosses $\pi/3$.
This first-order RW transition is shown by the gray region in Fig.~\ref{fig:phase}.
For $T<T_{\mathrm{RW}}$, the sectors are no longer distinct and the system changes
smoothly across $\Immu=\pi/3$, so the first-order region has a lower edge.
On the RW plane, the system has an exact $Z_2$ symmetry that maps
$\Immu\to2\pi/3-\Immu$, which is obtained by combining charge conjugation with a $Z_3$ center transformation.
An order parameter is the phase of the Polyakov loop
\begin{equation}
  \hat\Omega=\frac{1}{N_c\Ns^3}\sum_{\vec x}\mathrm{tr}\prod_{t=1}^{\Nt}U_4(\vec x,t),
  \label{eq:Polyakov}
\end{equation}
measured from the symmetry axis between the two sectors.
In the following, we consider $\Immu=\pi$, which is equivalent to $\Immu=\pi/3$ under RW symmetry, and employ $\ImO$ as the order parameter.

The light gray surface in Fig.~\ref{fig:phase} at $\hat\mu^2>-(\pi/3)^2$ represents the first-order
deconfinement transition. In the infinite quark mass limit, $1/m_q=0$, the
transition is of first order for all $\Immu$. It weakens as the quark mass
decreases. For Wilson quarks, the quark mass is controlled by the hopping parameter
$\kappa=1/(2am_q+8)$ with the lattice spacing $a$; $\kappa$ vanishes in the infinite
quark mass limit and increases as the quark mass decreases.
At $\hat\mu^2=0$ (bold line), the first-order transition terminates at the critical
point of heavy-quark QCD (circle) at $\kappa=\kappa_c$~\cite{Kiyohara:2021smr,Ashikawa:2024njc,Wada:2026abc}.
The first-order region
extends to smaller $m_q$ with increasing $\Immu$ and shrinks with increasing real $\mu$, as indicated by the red line.

The nature of the RW endpoint is determined by the way the first-order deconfinement surface intersects the RW plane.
In the heavy-quark region, the deconfinement surface and its mirror image under
$\Immu\to2\pi/3-\Immu$ meet the RW transition at $T_{\mathrm{RW}}$. Therefore, the
endpoint is a triple point (blue line).
For lighter quarks, the first-order deconfinement surface no longer reaches the RW plane,
and the endpoint of the RW first-order transition is a second-order point that belongs to the three-dimensional Ising universality class (red line on the RW plane).
The two regimes are separated by the TCP, where the three second-order critical lines merge~\cite{DElia:2009bzj,Bonati:2010gi,Philipsen:2014rpa}.
The phase structure around the TCP is governed by tricritical
scaling~\cite{deForcrand:2010he}. The critical exponents there take mean-field
values, $\nu=1/2$ ($y_t=2$), up to logarithmic corrections~\cite{Lawrie:1984}.
At still lighter quark masses, outside the range of Fig.~\ref{fig:phase}, the
endpoint of the RW first-order transition may become a triple point again~\cite{DElia:2009bzj,deForcrand:2010he}.

\section{Method}
\label{sec:method}

\subsection{Binder cumulant and finite-size scaling}

Although we focus on the TCP on the RW plane at $\hat\mu=i\pi$ in the following discussion, the method can be extended to other systems by choosing an appropriate order parameter. At this chemical potential, the imaginary part of the Polyakov loop, $\ImO$, serves as the order parameter. We define the Binder cumulant as
\begin{equation}
  \Bfour(\beta,LT)
  = \frac{\langle (\ImO)^4\rangle_c}
  {\langle (\ImO)^2\rangle_c^2} + 3,
  \label{eq:B4}
\end{equation}
where $\beta=6/g^2$, $LT$ is the aspect ratio, $L$ is the spatial extent, and $\langle X^n\rangle_c$ denotes the $n$th cumulant of $X$.

Near the critical coupling $\beta_c$, leading finite-size scaling implies that the Binder cumulant~\eqref{eq:B4} can be expressed as
\begin{equation}
\begin{aligned}
  \Bfour(\beta,LT) &= b_4 + c_4\,x + \mathcal{O}(x^2),\\
  x &\equiv (\beta-\beta_c)(LT)^{y_t}(\ln LT)^{\hat y_t},
\end{aligned}
  \label{eq:B4fss}
\end{equation}
where subleading corrections to scaling are neglected. Here, $b_4$ is the value of $\Bfour$ at $\beta=\beta_c$, $y_t=1/\nu$ is the thermal scaling exponent, and $\hat y_t$ is the exponent of the logarithmic correction, which is present at the TCP. 
Their values are specific to the universality class. Along the line of RW endpoints in Fig.~\ref{fig:phase}, $(b_4,y_t)$ takes the values $(1.5,3)$ on the line of triple points (blue), $(2,2)$ at the TCP, and approximately $(1.604,1.587)$~\cite{Czaban:2016yte} on the second-order line (red), which belongs to the three-dimensional Ising universality class.

In previous studies~\cite{Philipsen:2014rpa,Czaban:2016yte}, the values of $b_4$, $c_4$, $\beta_c$, and $y_t$ were extracted from the numerical results by fitting the data to the linear form of Eq.~\eqref{eq:B4fss} with $\hat y_t=0$, i.e., without the logarithmic correction. The critical value of $m_q$ at the TCP was then estimated by identifying where $y_t=2$. The fitted values of $b_4$, however, can deviate substantially from their limiting values because of finite-size effects, which suggests the need for a more sophisticated analysis.

\subsection{Derivative of the Binder cumulant}

Neglecting subleading corrections to finite-size scaling, the Binder cumulant is a function
of the single scaling variable $x$, $\Bfour(\beta,LT)=f(x)$,
where $f$ is a scaling function with $f(0)=b_4$.  Equation~\eqref{eq:B4fss} gives its
Taylor expansion to first order.
Taking the $\beta$ derivative thus yields
\begin{equation}
  \partial_\beta\Bfour(\beta,LT) = (LT)^{y_t}(\ln LT)^{\hat y_t}\,f'(x).
  \label{eq:dB4}
\end{equation}
We then take the ratio of the derivatives at two volumes with aspect ratios $LT$ and $sLT$ with $s>1$,
\begin{equation}
  \Rfour(\beta,LT,s)\equiv
  \frac{\partial_\beta\Bfour(\beta,sLT)}{\partial_\beta\Bfour(\beta,LT)} .
  \label{eq:R4def}
\end{equation}
At $\beta=\beta_c$, where $x=0$ for both volumes, $f'(0)$ cancels provided that $f'(0)\ne0$, and
Eq.~\eqref{eq:dB4} gives $\Rfour\simeq s^{y_t}\bigl[\ln(sLT)/\ln(LT)\bigr]^{\hat y_t}$, and hence
\begin{equation}
  \frac{\ln\Rfour(\beta_c,LT,s)}{\ln s}
  \simeq y_t + \frac{\hat y_t}{\ln s}\ln\frac{\ln(sLT)}{\ln(LT)}
  \;\xrightarrow{LT\to\infty}\; y_t .
  \label{eq:R4}
\end{equation}
This quantity gives access to $y_t$.
In our simulations, $\ln\Rfour/\ln s$ exhibits a peak near the transition. The peak position approaches $\beta_c$ as $LT\to\infty$. We use the peak height to estimate $y_t$ at the TCP and along the second-order line. In the triple-point regime, the peak height can exceed $y_t$. 
At $\beta_c$, the result is independent of the functional form of $f$, and the logarithmic correction appears in the second term of Eq.~\eqref{eq:R4} and vanishes in the thermodynamic limit.
Near $\beta_c$, the same estimate applies if $f'$ can be regarded as constant,
i.e., if the linear approximation in Eq.~\eqref{eq:B4fss} holds for both volumes,
since $f'(x_{sLT})/f'(x_{LT})\simeq1$ there.
The logarithmic term decreases only slowly, as $\hat y_t/\ln(LT)$ for fixed $s$,
which makes large volumes essential.

\section{Lattice setup}
\label{sec:setup}

We consider $N_f=2$ QCD with the Wilson gauge action
$S_g=-6N_{\mathrm{site}}\beta\hat P$ and degenerate Wilson quarks with the hopping parameter
$\kappa$, where $N_{\mathrm{site}}=\Ns^3\Nt$ and the plaquette $\hat P$ is
normalized to unity in the weak-coupling limit.
In the HPE, the quark determinant is expanded in powers of $\kappa$,
$\ln\det M=-\sum_{n}\kappa^n\,\mathrm{tr}\,B^n/n$, where $B$ is the hopping matrix,
and only closed loops survive the trace.
There are Wilson-type loops of length $n=4,6,\dots$ and Polyakov-type loops that wind along
the temporal direction with $n=\Nt,\Nt+2,\dots$~\cite{Kiyohara:2021smr,Ashikawa:2024njc,Kitazawa:2026hpe}.
In the presence of a chemical potential $\hat\mu=\mu/T$, a Polyakov-type loop that winds
once in the positive (negative) temporal direction acquires a factor of $e^{\hat\mu}$ ($e^{-\hat\mu}$).
At $\Nt=4$ the leading-order (LO) action, of $\mathcal{O}(\kappa^4)$, reads
\begin{equation}
  S_{\mathrm{LO}} = -6\beta^*N_{\mathrm{site}}\hat P
  -\frac{\lambda}{2}\Ns^3\left(e^{\hat\mu}\hat\Omega+e^{-\hat\mu}\hat\Omega^*\right),
  \label{eq:SLO}
\end{equation}
with the Polyakov loop $\hat\Omega$ of Eq.~\eqref{eq:Polyakov} and
\begin{equation}
  \beta^*=\beta+16N_cN_f\kappa^4 ,\quad \lambda = 2^{\Nt+2}N_cN_f\kappa^{\Nt}=64N_cN_f\kappa^4 .
  \label{eq:lambda}
\end{equation}
The Wilson-loop part of the LO term is absorbed into the shift of $\beta$, and
$\lambda$ parameterizes the quark mass: increasing $\lambda$ corresponds to decreasing the quark mass.

In this study, we restrict ourselves to $\hat\mu=i\pi$, which is equivalent to the RW
plane at the back of Fig.~\ref{fig:phase}. In this case, we obtain $e^{\pm\hat\mu}=-1$ and
Eq.~\eqref{eq:SLO} becomes
\begin{equation}
  S_{\mathrm{LO}} = -6\beta^*N_{\mathrm{site}}\hat P + \lambda\Ns^3\,\mathrm{Re}\,\hat\Omega .
  \label{eq:SLOipi}
\end{equation}
The action in Eq.~\eqref{eq:SLOipi} is real, so there is no sign problem. The action is invariant under charge
conjugation $\hat\Omega\to\hat\Omega^*$. This is the $Z_2$ symmetry of the RW endpoint,
whose order parameter is $\ImO$.
In this work, configurations are generated with the LO action, Eq.~\eqref{eq:SLOipi}.
Since it consists only of the plaquette and the Polyakov loop,
we can use a local heatbath algorithm, which is much cheaper
than the hybrid Monte Carlo algorithm for full QCD~\cite{Kiyohara:2021smr,Ashikawa:2024njc}.

The next-to-leading-order (NLO) terms, of $\mathcal{O}(\kappa^6)$, consist of the
six-link Wilson loops (rectangle, chair and crown) and the Polyakov-type loops with one
spatial excursion, $\hat\Omega_1$ and $\hat\Omega_2$, where the subscript denotes the number of temporal links in the excursion~\cite{Kiyohara:2021smr}.
At $\hat\mu=i\pi$ and $\Nt=4$, they read
\begin{align}
  S_{\mathrm{NLO}} = -2N_cN_fN_{\mathrm{site}}\,\kappa^6
  \bigl[&384\hat W_{\mathrm{rec}}+768\hat W_{\mathrm{chair}}+256\hat W_{\mathrm{crown}} \nonumber\\
  &-192\,\mathrm{Re}\,\hat\Omega_1-96\,\mathrm{Re}\,\hat\Omega_2\bigr] .
  \label{eq:SNLO}
\end{align}
The NLO terms are not included in the configuration generation but are taken into account by reweighting with $S_{\mathrm{NLO}}$. 
Multipoint reweighting~\cite{Ferrenberg:1989ui} is used to scan $\beta$ and $\lambda$
continuously, which also provides $\Bfour$ and its $\beta$ derivative.

The simulations are performed at $\Nt=4$ with aspect ratios
$LT=\Ns/\Nt=6,8,9,10,12,15$ ($\Ns=24$--$60$).
For each volume, configurations are generated at seven $(\beta,\lambda)$ points,
with $6\times10^6$ measurements per point ($4\times10^6$ for $LT=15$).
The aspect ratios and statistics are substantially larger than those in 
Refs.~\cite{Philipsen:2014rpa,Czaban:2016yte}.

For each $\lambda$ and each pair of adjacent volumes, we compute $\ln\Rfour/\ln s$
as a function of $\beta$ by multipoint reweighting and use its maximum as an estimate of $y_t$.

\section{Results}
\label{sec:results}

\begin{figure}[t]
  \centering
  \includegraphics[width=\columnwidth]{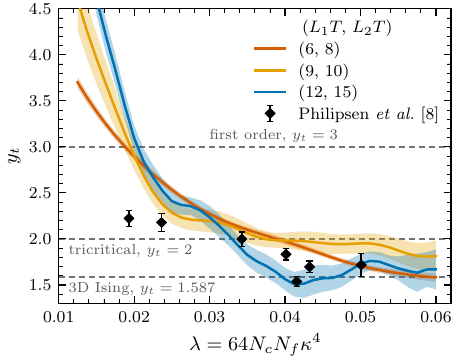}
  \caption{Estimates of $y_t$ as a function of $\lambda$ for adjacent volume pairs
  $(L_1T,L_2T)$. Bands show the statistical errors.
  Diamonds are the results of Ref.~\cite{Philipsen:2014rpa}.}
  \label{fig:yt_adj}
\end{figure}

In Fig.~\ref{fig:yt_adj}, we plot the resulting estimate of $y_t$ as a function of $\lambda$ for several pairs of aspect ratios $(L_1T,L_2T)$.
The estimated $y_t$ varies smoothly between the triple-point value $y_t=3$ at
$\lambda\simeq0.02$ and the three-dimensional Ising value for $\lambda\gtrsim0.04$. The horizontal dashed lines indicate the first-order, tricritical, and three-dimensional Ising values. From the point where the curves cross the tricritical value $y_t=2$, we estimate
\begin{equation}
  \lambda_{\rm TCP} \simeq 0.03,
\end{equation}
which corresponds to $\kappa_{\mathrm{TCP}}\simeq0.094$ and is consistent with the $\Nt=4$ result of 
Ref.~\cite{Philipsen:2014rpa}.
As $LT$ increases, the variation in the estimated $y_t$ near the TCP becomes sharper, consistent with the discontinuous change in $y_t$ between the triple-point and second-order values across the TCP in the thermodynamic limit. 
For smaller $\lambda$, the estimated $y_t$ exceeds the triple-point value $y_t=3$.
This is because the location of the maximal slope of $\Bfour$ in $\beta$ shifts
between the two volumes, so that $f'$ in Eq.~\eqref{eq:dB4} cannot be regarded as constant.

Figure~\ref{fig:yt_adj} also shows the results of Ref.~\cite{Philipsen:2014rpa},
obtained from fits to the Binder cumulant on lattices with $LT\le5$.
For $\lambda\gtrsim0.04$ they are close to our results,
whereas for $\lambda\lesssim0.03$ they stay around $y_t\simeq2$
and do not reach the first-order value $y_t=3$ that our results approach.
This difference may be attributed to the small $LT$ and the fit ansatz without the logarithmic correction term.
Nevertheless, it is worthwhile to note that the two analyses yield similar values of $\lambda$ at which $y_t=2$.

The values of $y_t$ in Fig.~\ref{fig:yt_adj} are the peak heights themselves,
i.e., the maxima of $\ln\Rfour/\ln s$ with respect to $\beta$, without subtracting the logarithmic term.
For the volume pairs used here, the coefficient of $\hat y_t$ in Eq.~\eqref{eq:R4},
$\ln[\ln(sLT)/\ln(LT)]/\ln s$, decreases only slowly from $0.52$ for $(LT,sLT)=(6,8)$
to $0.39$ for $(12,15)$. Although it may be possible to subtract this correction term using a fit ansatz, our data are not precise enough to perform such an analysis. We thus leave the subtraction of this term to future work.

\section{Conclusions and outlook}
\label{sec:concl}

In this work, we proposed a new method to determine the location of a TCP
based on the derivative of the Binder cumulant.
The method extracts the critical exponent $y_t$ directly in a systematic manner,
and the logarithmic corrections are suppressed in the large-volume limit.
The method thus avoids biases associated with the choice of fit function and can be applied 
whether or not logarithmic corrections are present.
As a demonstration, we applied the method to the TCP on the RW plane in $N_f=2$
heavy-quark QCD.
Large-volume ($LT$ up to 15) and high-statistics simulations, made possible by
the HPE combined with a heatbath algorithm, allowed us to suppress finite-volume effects.
We found that the estimated $y_t$ crosses the tricritical value $y_t=2$ at $\lambda_{\mathrm{TCP}}\simeq0.03$, which is consistent with the earlier $\Nt=4$ study~\cite{Philipsen:2014rpa}.

Future work includes the application of our method to a search for the TCP in the chiral limit.
Since the method extracts critical exponents directly, it is also expected to
contribute to a precise determination of the QCD phase diagram at finite density.
Furthermore, the structure of Lee--Yang zeros near the TCP is still
largely unexplored, which motivates the development of new methods based on
Lee--Yang zeros~\cite{Wada:2024qsk}.

\section*{Acknowledgements}
This work was supported in part by JSPS KAKENHI Grant Numbers JP22K03593, JP24K07049, and JP26KJ1395 and by the Center for Gravitational Physics and Quantum Information (CGPQI) at the Yukawa Institute for Theoretical Physics. This work was carried out using computational resources of the supercomputer Camphor3 at the Academic Center for Computing and Media Studies, Kyoto University, through the HPCI System Research Projects (Project ID: hp260166), SQUID at D3 Center, The University of Osaka, and Heian at YITP, Kyoto University.


\end{document}